\documentclass{jpsj3}
\usepackage{bm}
\usepackage{txfonts}

\title{Lattice-Assisted Ordering of Headless Heisenberg Spins 
into a BKT-like State on a Triangular Lattice}

\author{Kazuya SAITO$^{1,2}$\thanks{saito.kazuya.gm@u.tsukuba.ac.jp}}
\inst{$^1$Center for Computational Sciences, University of Tsukuba,\\ 
Tsukuba, Ibaraki 305-8577, Japan \\
$^2$Center for Thermal and Entropic Science, Graduate School of Science,\\ 
The University of Osaka, Toyonaka, Osaka 560-0043, Japan}

\abst{A spin ensemble specified in the title is investigated using Monte Carlo simulations.
The model assumes a three-body interaction that favors perfect order on each sublattice
($3\times 3$-superstructure) and
acts among three spins at the vertices of minimal triangles on the lattice.
Under periodic boundary conditions, 
a negative nematic order parameter appears below a particular temperature.
Its absolute magnitude and 
the nematic correlation on each sublattice decay as power-laws 
with system size and distance, respectively. 
The ordering into this quasi-long-range order consistent with the Hohenberg-Mermin-Wagner theorem
resembles the Berezinskii-Kosterlitz-Thouless (BKT) transition.
The implications are discussed in relation to a plausible phase transition reported by the author 
[\textit{J. Phys. Soc. Jpn.} \textbf{90}, 124003 (2021)] 
for an interaction that favors a finite twist between neighboring spins on the same lattice.
}

\begin{document}
\maketitle


The emergence of order in ensembles of microscopic entities is 
a central and intriguing issue in statistical physics.\cite{landau,Ising,Landau_1d,3dIsing,onsager,AF3Potts_jcp,junglegym_epl} 
In this context, the question of whether such order is possible is fundamental. 
The Hohenberg-Mermin-Wagner theorem\cite{hoh,mw} (HMW theorem) is 
a prominent answer in dimension two. 
It states 
that order resulting from any symmetry-breaking in the thermodynamic limit is impossible 
if the entities have a continuous degree of freedom. 
The theorem is often regarded as a statement about the impossibility of phase transitions 
because the emergence of order is qualitatively characterized by a change in symmetry 
after appropriate averaging. 
However, exotic phase transitions in dimension two,\cite{berezinskii,kt,kt2,kawamura} 
which occur in models of ordinary spins, i.e., those with a head and tail, 
cannot be ignored and seem relevant to this study.

In a previous paper,\cite{exMS_2d} 
we reported on a symptom of a phase transition in a continuous spin model 
on a triangular lattice (in dimension two). 
The model was originally constructed in the context of liquid crystals:\cite{Ensemble,exMS} 
the spins are headless, as in the Maier-Saupe model for uniaxially ordered (nematic) liquid crystals,\cite{ms} 
and favor a mostly parallel arrangement of interacting spins with a constant mutual twist. 
Notably, the so-called Berezinskii-Kosterlitz-Thouless (BKT) transition\cite{berezinskii,kt,kt2}
has recently been established not to occur
in headless spins on the square lattice (in dimension two) for the simple ferroic interaction.\cite{oshikawa}
The preference for twist 
results in a marked difference in the ground states of bipartite and tripartite lattices. 
However, the behavior in high dimensions of three\cite{exMS} and four\cite{exMS4d} can be summarized 
as a phase sequence of 
disordered phase $\rightarrow$ nematic phase $\rightarrow$ twist-adopted ordered phase 
upon cooling. 
The last phases appear to connect trivially to the respective ground state with macroscopic degeneracy 
either continuously or discretely. 
On the triangular lattice,\cite{exMS_2d,exMS_2d2} 
ordering into the nematic state was obscured, consistent with the HMW theorem.\cite{hoh,mw} 
Despite the absence of system-wide symmetry breaking, contrastingly, 
the last ordering seemed to persist: 
a pronounced peak in heat capacity and 
a significant slowing down of relaxation dynamics with positive dependence on system size.\cite{exMS_2d} 
A non-system-wide ``$3\times 3$-superstructure'' consisting of three sublattices was driven 
by an effective three-body interaction due to the preference for the twist.
Although we discussed some aspects of this transition,  we could not clarify it.
 
In this paper, 
we present and examine numerically a new model of continuous spins 
to clarify the role of the three-body interactions on the triangular lattice. 
To avoid unnecessary complexity, we eliminate the macroscopic degeneracy of the ground state, 
which was present in the previous model and could contribute to disorder in the ground state.\cite{exMS_2d}

\begin{figure}[b]
\begin{center}
\includegraphics[width=6.5cm]{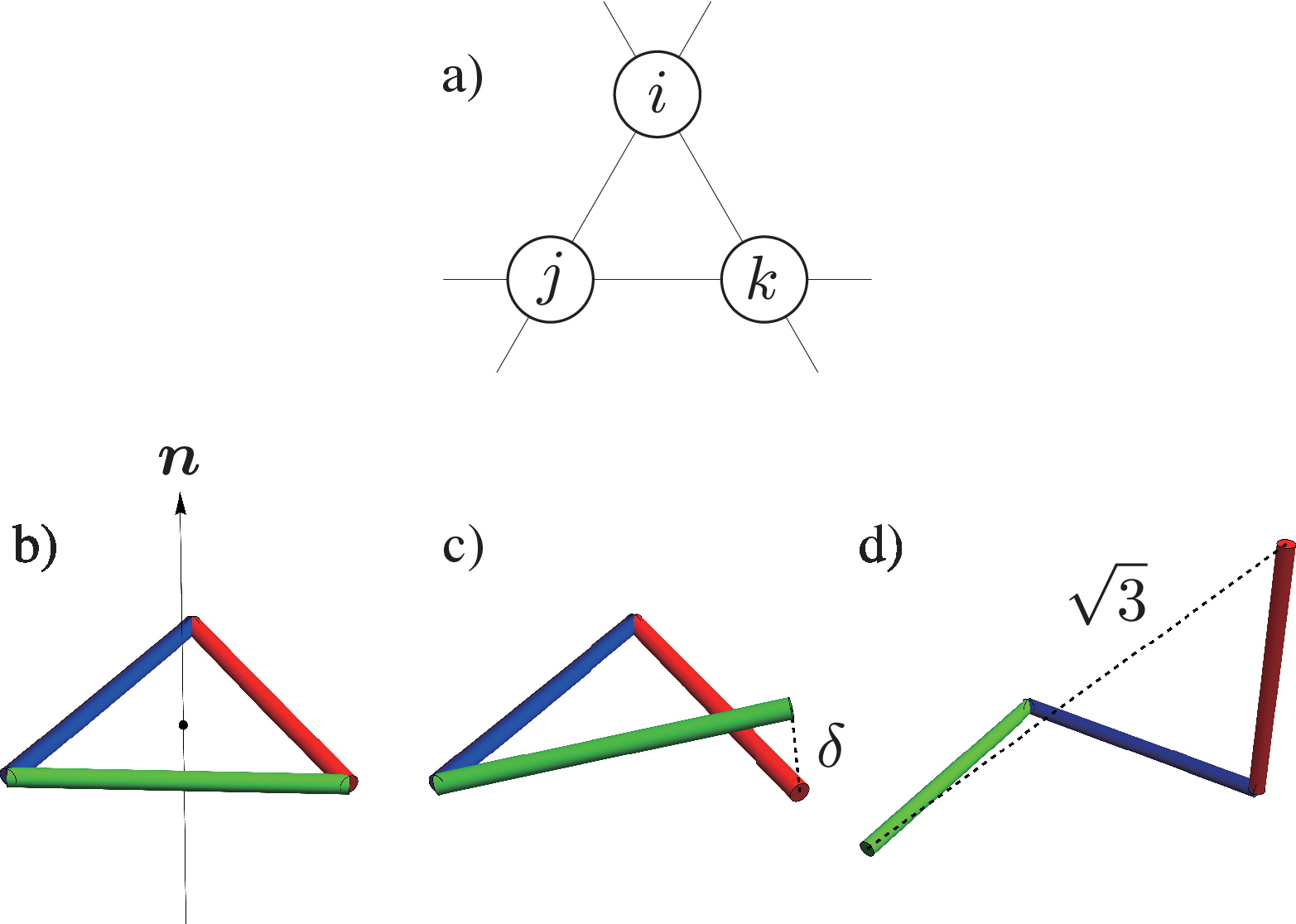}
\caption{(Color online) 
Assumed three-body interaction. Colored rods are headless spins on sites $i,j$ and $k$.
a) Three sites of interacting spins on the triangular lattice.
b) Spin configuration in a state of minimum energy ($\varepsilon_{ijk}=0$) 
with the nematic (uniaxial) director $\bm{n}$,
whose direction (up or down) has no physical meaning.
c) A general case with energy $\varepsilon_{ijk}=V_0\delta^2$.
d) A maximum energy state  ($\varepsilon_{ijk}=3V_0$), in which
three spins are mutually orthogonal.}
\label{f1}
\end{center}
\end{figure}

Although headless spins are under consideration,
treating ordinary unit spins (with heads) is easier to describe and implement.
Specifically, the model is a Heisenberg-type model.
We denote each spin as a classical spin with a head, $\bm{s}_i$, at lattice site $i$ on a triangular lattice
(with a unit lattice spacing).
We assume the energy of an interacting trio of three spins 
$\{\bm{s}_i, \bm{s}_j, \bm{s}_k\} $ (Fig.\ \ref{f1}a) is given by
\begin{equation} 
\varepsilon_{ijk} = 
V_0\times \min \left\{ \left. \left|\bm{s}_i\divideontimes\bm{s}_j\divideontimes\bm{s}_k\right|^2 
\ \right| \, \divideontimes\in \{+,-\}\right\}, 
\label{interaction}
\end{equation}
with $V_0>0$,
irrespective of the orientation of a triangle of interacting spins' sites (upright or downward).
Namely, the energy is defined as the squared minimum gap 
of a tetragon (in dimension three) with three edges of unit length, as shown in Fig.\ \ref{f1}c.
This quantity is uniquely defined and consistent 
with the headless nature of the spins under consideration.
The interaction energy vanishes if the three interacting spins can 
form an equilateral triangle (Fig.\ \ref{f1}b).
On the other hand, it is maximal at $3$ when the three spins are mutually orthogonal (Fig.\ \ref{f1}d).
Therefore, $0\le \varepsilon_{ijk}\le 3$.

The energy of the whole system is given by
\begin{equation}
E =\sum_{\mathrm{all\ } \triangle} \varepsilon_{ijk}.
\end{equation}
When each of the three sublattices bears parallel spins and they form an equilateral triangle,  
the system's energy is minimized to zero.
On the other hand, the absolute maximum of the system energy is $6NV_0$.
The ground state is characterized by a $3\times 3$-superstructure.
It is quite similar to that of the antiferromagnetic Heisenberg model (of ordinary spins) on the triangular lattice.\cite{kawamura}
 
While the assumed interaction (Eq.\ \ref{interaction}) does not have a direct action to align neighboring spins,
it does so within each sublattice.
The nematic order parameter,\cite{deGenneBook} defined as
\begin{equation}
\sigma =\langle P_2(\cos\theta_i)\rangle,\label{nematic}
\end{equation}
where $\theta_i$ is the angle from the uniaxial 
(``preferred" in ordinary nematic phases in contrast to the present case) axis
and $P_2(\cdot)$ is the second-order Legendre polynomial, 
becomes finite at $-\frac{1}{2}$ in the ground state
due to the threefold symmetry of the spin configuration (Fig.\ \ref{f1}b).
Therefore, it might sense orderings into states that are smoothly connected to the ground state:
vanishing in the (isotropically) disordered state vs.\ finite magnitude in finite systems subject to simulations under periodic boundary conditions.
Furthermore, we will use the same quantity for each sublattice.
Although those are not well defined if the basic patch of size $L\times L$ is inconsistent with the $3\times 3$-superstructure,
the spatial correlation function as a function of the distance ($\bm{r}$) between sites, 
which is defined
\begin{equation}
\langle P_2[\bm{s}(\bm{0})\cdot\bm{s}(\bm{r})]\rangle,\label{cor_func}
\end{equation}
is confirmed to be meaningful for $|\bm{r}|\lesssim L/10$ provided a distinction among sublattices.

Monte Carlo (MC) simulations were performed using the Metropolis algorithm \cite{mc}. 
A trial spin orientation was uniformly generated using the Mersenne Twister algorithm.\cite{MT}
As the relaxation slows near and below a ``phase transition,''
the number of MC trials was set depending on the temperature: 
$2\times 10^5$ steps per spin for $T>0.435V_0/k_\mathrm{B}$, 
whereas $1\times 10^6$ steps below the border. 
The last one-fifth of trials at each temperature was used to calculate equilibrated physical quantities.
The system sizes were $L^2$ with $L=75$, $120$, $150$, $299$, $300$, and $600$.
Of these, the fourth is not consistent with the $3\times 3$-superstructure.
Due to severe computational demands,
the nematic order parameter and correlation functions were calculated
from $100$ snapshots evenly sampled after the equilibration period.

\begin{figure}
\begin{center}
\includegraphics[width=7.5cm]{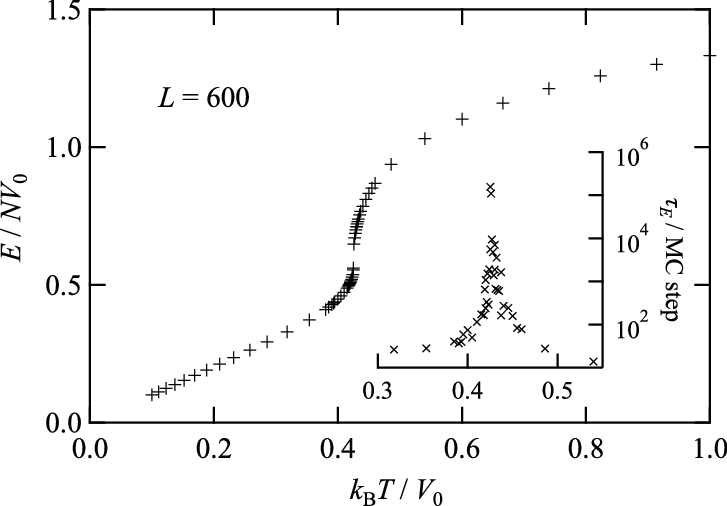}
\caption{ 
Energy per spin of a system ($L=600$).
The inset shows the apparent relaxation ``time'' (MC steps) monitored via the system energy.
}
\label{e_temp_dep}
\end{center}
\end{figure}

Figure \ref{e_temp_dep} shows the energy (per spin) against temperature for $L=600$.
It exhibits a remarkable sigmoidal dependence, reminiscent of critical phenomena.
Simulations with a small temperature step ($\Delta T = 0.001V_0/ k_\mathrm{B}$) suggest 
the inflection point $T_\mathrm{p}$ lies in $0.425 < k_\mathrm{B} T/V_0<0.426$ for $L = 600$. 
The anomalous heat capacity beyond the equipartition background ($C/N=k_\mathrm{B}$,
seen in the proportionality between temperature and energy)
involves an apparent excess entropy of $\Delta S\approx k_\mathrm{B}\ln 3$ per spin.
Around $T_\mathrm{p}$, the relaxation after changing a set temperature 
becomes significantly prolonged, as in the previous case of 
headless spins favoring twists,\cite{exMS_2d} as shown in the inset of Fig.\ \ref{e_temp_dep}.
Here, the apparent relaxation ``times'' (MC steps) were estimated 
by na\" ively fitting the energy relaxation to an exponential function. 
Note that fitting to such a simple function does not imply the adequacy of this functional form 
but merely simplifies the choice.

\begin{figure}
\begin{center}
\includegraphics[width=7.5cm]{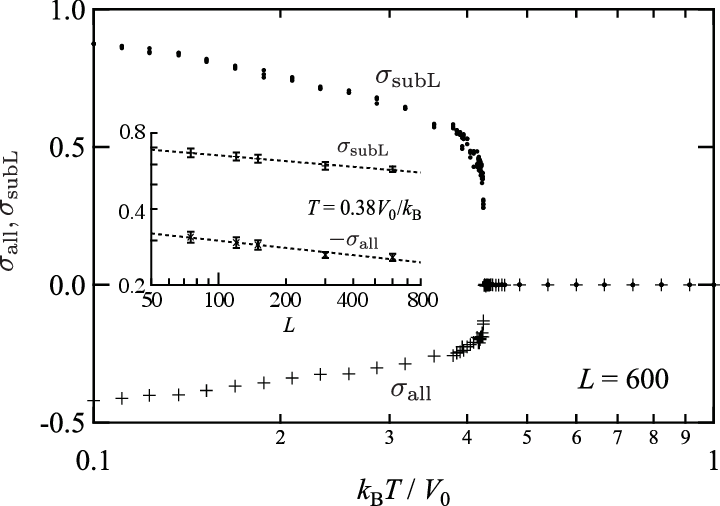}
\caption{
Nematic order parameters $\sigma$ of the whole system ($\sigma_\mathrm{all}$, plus) 
and sublattices ($\sigma_\mathrm{subL}$, dot) for $L=600$.
The latter consists of three points for each of the former because of the  three sublattices.
The inset shows their system size dependence for $L=75$, $120$, $150$, $300$ and $600$ 
at $T=0.38 V_0/k_\mathrm{B}$ on a double logarithmic scale.
}
\label{sublattice}
\end{center}
\end{figure}

The HMW theorem\cite{hoh,mw} essentially relies on the vanishing of orientational correlation
in the long-distance limit. 
The periodic boundary condition we employ prevents this vanishing; 
instead, it forces spins apart by $L$ to have the same orientation.
The simplest case is a rotation by an integer multiple of $2\pi$ over the period $L$.
Unless this integer is zero, the central axis of the rotation defines a particular direction in the system.
The presence of such a direction imposes strong constraints on the components of the directional order:
the component along this direction remains finite, while the orthogonal components vanish.
Although this applies to any continuous model, 
it is vitally important for the present model,
where the directors of the whole system (Fig.\ \ref{f1}b) and the sublattices are expected to be nonparallel.

Figure \ref{sublattice} shows the nematic order parameter (Eq.\ \ref{nematic}).
It vanishes above $T_\mathrm{p}$,
and becomes consistently negative below this temperature.
However, the nematic order parameter depends on the system size,
as shown in the inset of Fig.\ \ref{sublattice}.
The dependence appears to follow a power law.
Because of this dependence, the order vanishes in the limit of large system size.
Therefore, the observed order accompanying symmetry breaking does not contradict 
the HMW theorem.\cite{hoh,mw}

Figure \ref{sublattice} also shows the nematic order parameters of each sublattice.
At $T > T_\mathrm{p}$, the order parameters are essentially zero for each sublattice.
On the other hand, for $T \lesssim T_\mathrm{p}$, 
the order parameters of the sublattices (say, R, G, and B) are equal to one another within scatter
and take a positive value.
Moreover, the director, 
which is a headless unit vector along the unique axis (see Fig.\ \ref{f1}b),
of the whole system ($\bm{n}$) and sublattices ($\bm{n}_\mathrm{X}$, X $=$ R, G, B) satisfies
the following relations: 
\begin{eqnarray}
|\bm{n}\cdot\bm{n}_\mathrm{X}|&\approx& 0\\
|\bm{n}_\mathrm{X}\cdot\bm{n}_\mathrm{Y}|&\approx& \frac{1}{2} \hspace{5mm} (\mathrm{X}\ne\mathrm{Y}).
\end{eqnarray}
These are the expected properties of the ground state from the assumed interaction (Eq.\ \ref{interaction}).
These observations imply no rotation in systems subjected to the present simulation
under periodic boundary conditions up to $L=600$.

The successful detection of a phase transition by a nematic order parameter may suggest
a first-order nature of the phase transition in the thermodynamic limit,
since the nematic order parameter is sign asymmetric.\cite{deGenneBook}
Still, Fig.\ \ref{e_temp_dep} indicates the latent heat involved must be very small
and may disappear in that limit.
Even if the transition is of first order, its character would be weak.

\begin{figure}
\begin{center}
\includegraphics[width=7.5cm]{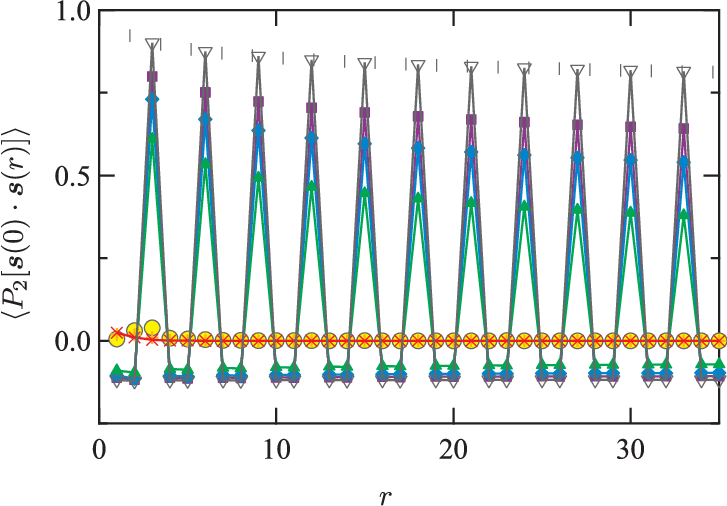}
\caption{(Color online)
Nematic correlations of a system with $L=600$ along the axes under periodic boundary conditions
as a function of distance ($r$) from the respective starting spin at several temperatures.
Cross, $k_\mathrm{B}T/V_0=1.000$; plus, $k_\mathrm{B}T/V_0=0.740$; 
closed circle, $k_\mathrm{B}T/V_0=0.540$; filled triangle, $k_\mathrm{B}T/V_0=0.393$; 
filled diamond, $k_\mathrm{B}T/V_0=0.286$; filled square, $k_\mathrm{B}T/V_0=0.209$;
inverted triangle, $k_\mathrm{B}T/V_0=0.100$. 
Vertical bars are along diagonal lines at $r$ equal to integer multiples of $\sqrt{3}$ (on the sublattice 
to which the starting spin belongs) at  $k_\mathrm{B}T/V_0=0.100$.
}
\label{cor_temp_dep}
\end{center}
\end{figure}

The correlation function (Eq.\ \ref{cor_func}) changes its shape above and below $T_\mathrm{p}$, as shown in
Fig.\ \ref{cor_temp_dep}.
Above $T_\mathrm{p}$, it is essentially null, reflecting 
that the interaction (Eq.\ \ref{interaction}) does not align neighboring spins.
Below $T_\mathrm{p}$, it exhibits a clear structure, in which
the correlation on the same sublattice ($|\bm{r}|=3k$ with integer $k$) is positive,
whereas those on different sublattices ($|\bm{r}|=3k\pm 1$) are negative.
Notably, those for $L=300$ and $299$ were practically the same,
despite the latter's incompatibility with the system-wide $3\times 3$-superstructure 

\begin{figure}
\begin{center}
\includegraphics[width=8cm]{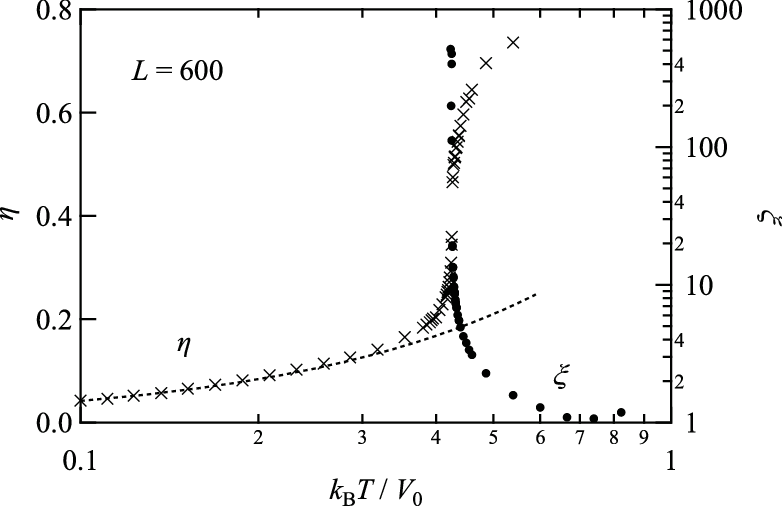}
\caption{
Correlation length $\xi$ (cross, right axis) and the index $\eta$ (filled circle, left axis) 
characterizing the power-law decay of the nematic correlation on each sublattice 
as a function of distance for $L=600$.
The dotted curve is given by $\eta(T) =0.42 k_\mathrm{B}T/V_0$, which closely approximates the temperature dependence of $\eta$ below $T\approx 0.3 V_0/k_\mathrm{B}$.}
\label{eta_xi}
\end{center}
\end{figure}

The correlation vanishes very quickly with increasing distance from the initial spin at high temperatures. 
Just above $T_\mathrm{p}$, they exhibit a symptom of order. 
Note that the correlation on the same sublattice depends only on distance, 
as confirmed by those on diagonal lines
($|\bm{r}|=\sqrt{3}k$), which follow the same decay curve as that of $|\bm{r}|=3k$ in Fig.\ \ref{cor_temp_dep}.
The decay on the diagonal lines was fitted to the following:
\begin{equation}
\sigma_0 r^{-\eta}e^{-r/\xi}.
\label{cor_decay}
\end{equation}
The correlation length $\xi$ increases as the temperature approaches $T_\mathrm{p}$,
as shown in Fig.\ \ref{eta_xi}.

\begin{figure}
\begin{center}
\includegraphics[width=7.5cm]{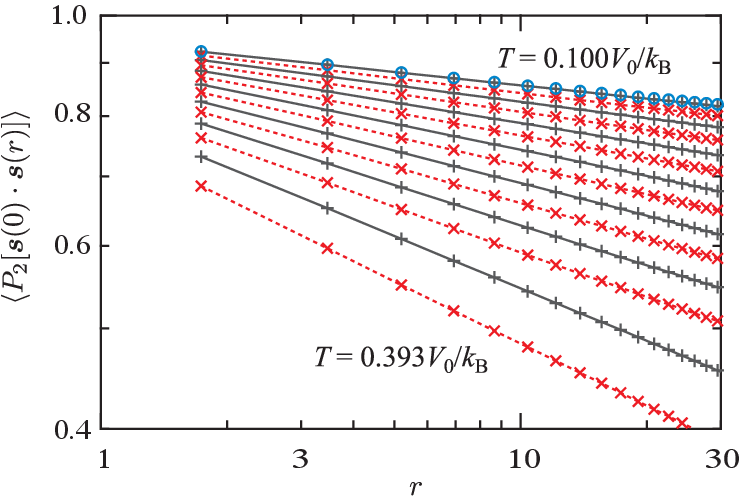}
\caption{(Color online)
Double-logarithmic plot of the nematic correlation functions between sites on the same sublattice
as a function of distance ($r$) from the respective starting spin below $T_\mathrm{p}$.
Alternate line types are for clarity. 
Crosses and pluses, $L=600$ at $k_\mathrm{B}T/V_0 = 0.393$, $0.354$, $0.318$, $0.286$, 
$0.258$, $0.232$, $0.209$, 
$0.188$, $0.169$, $0.152$, $0.137$, $0.123$, $0.110$, $0.100$ (from bottom to top); 
circle, $L=300$ at $k_\mathrm{B}T/V_0 = 0.100$. 
}
\label{cd_loglog}
\end{center}
\end{figure}

Figure \ref{cd_loglog} shows the decay of correlations on a sublattice below $T_\mathrm{p}$ 
averaged over the three physically equivalent sublattices.
The decay of correlations in Fig.\ \ref{cd_loglog} looks remarkably linear on a double-logarithmic scale.
Despite the possibility that such a power-law decay could seriously affect the dependence 
under periodic boundary conditions, the results for different system sizes coincide well, 
as shown there ($L = 600$ and $300$). 
The power-law decay rationalizes the similar dependence of the order parameter
in the inset of Fig.\ \ref{sublattice},
despite the difficulty in relating them, 
since they characterize the decays of related but different quantities.
The power index, $\eta$, characterizing the decay of the correlation on each sublattice was extracted 
assuming $\xi \gg 1$ in Eq.\ \ref{cor_decay} below $T_\mathrm{p}$. 
The index depends linearly on temperature below $T\lesssim 0.3 V_0/k_\mathrm{B}$, 
above which it increases more rapidly.
A power-law decay with a linear temperature dependence of the power index 
is characteristic of the ordered phase of the BKT transition.\cite{berezinskii,kt,kt2}  
Therefore, we can characterize the ordered phase of the present model as BKT-like.

\begin{figure}
\begin{center}
\includegraphics[width=7.5cm]{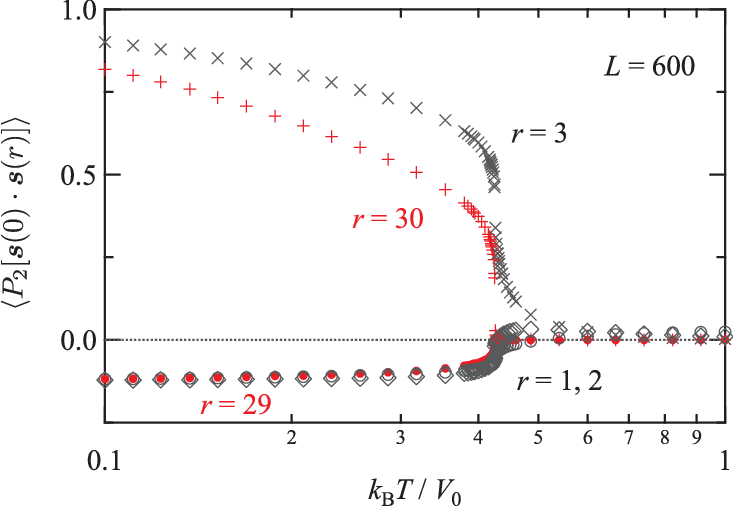}
\caption{(Color online)
Examples of the temperature dependence of the nematic correlation at specified distances along the
lattice axis for $L=600$.
Diamond, $r=1$; circle, $r=2$; cross, $r=3$; dot, $r=29$; plus, $r=30$.
Sites at $r=3$ and $r=30$ are on the same sublattice as the starting spin, whereas the others are not.
The correlation at $r=28$ (not shown) is indistinguishable from that at $r=29$ on this scale.}
\label{cl_summary}
\end{center}
\end{figure}

Given the occurrence of a phase transition at $T_\mathrm{p}$, 
we briefly discuss its nature. 
The most notable point is that the observed transition behaviors closely resemble
those reported in the previous paper\cite{exMS_2d} for headless classical spins 
that favor a finite twist between interacting spins on the triangular lattice.
The resemblance includes the marked slowdown of equilibration near the transition,
the involved entropy, and the power-law decay of the correlation function as a function of distance
in the ordered phase.
Because the previously assumed interaction had a duality of ferroic and antiferroic,
the nature of the transition driven by the effective three-body interaction was obscured.
Moreover, the macroscopic degeneracy of the ground state might have complicated the difficulty.
In contrast, the purely three-body interaction in this study yields a clear result.
The ordered phase certainly exhibits the $3\times 3$-superstructure locally, 
as evidenced by the nematic correlation functions as a function of distance (Fig.\ \ref{cor_temp_dep}). 
Despite being local, this superstructure reduces the sixfold symmetry of the disordered phase 
on the triangular lattice to threefold on average. 
In this context, the local, i.e., non-system-wide symmetry-breaking may characterize 
the phase transition found in the present model, as exemplified in Fig.\ \ref{cl_summary},
where the correlation at $r=30$ behaves like a locally-defined order parameter. 
This interpretation is essentially the same as that 
in the previous paper.\cite{exMS_2d}
Importantly, similar phase transitions occur in neither square nor Kagome lattices.\cite{exMS_2d,Ensemble}
The latter involves spin trios as essential units. 
In the former, on the other hand, a local $2 \times 2$-superstructure 
originating from the antiferroic nature does not alter the lattice symmetry even locally, 
despite its growth at low temperatures. 
Thus, the identified phenomenon is specific to the triangular lattice and is reasonably characterized as a ``lattice-assisted ordering.''
Looking for real counterparts is therefore guided toward hexagonal layered systems, 
such as the exfoliated surfaces of graphite and related compounds.

Choosing the opposite sign of $V_0$ would significantly alter the properties of the ground state 
while keeping a plausible formation of a $3\times 3$-superstructure.
For example,
the nematic order parameter (Eq.\ \ref{nematic}) of the whole system
would not detect the (quasi-long-range) order.
The possibility of a similar ordering might be interesting.

In summary, 
we proposed a new continuous spin model with three-body interactions on a triangular lattice 
to explore the possibility of a phase transition in dimension two, 
where the HMW theorem prohibits system-wide orientational order. 
Unlike the previous model, for which a symptom of a phase transition was reported, 
the present model's ground-state is free from macroscopic degeneracy. 
Monte Carlo simulations of systems (up to $L=600$) 
that were both compatible and incompatible with the $3\times 3$-superstructure indicated 
the plausible occurrence of a phase transition 
without system-wide symmetry-breaking of spin orientations, 
consistent with the HMW theorem. 
We emphasized the essential role of the lattice's local orientational symmetry, 
which enables the transition on the triangular lattice but not on the square lattice, 
as a key feature of the identified phase transition.
Accordingly, we characterized the observation as a lattice-assisted ordering
into a BKT-like state.

\begin{acknowledgment}


The author thanks H.\ Tasaki of Gakushuin University for his valuable suggestions.
This work was supported in part by JSPS KAKENHI Grant Number JP26K01574.

\end{acknowledgment}





\end{document}